\documentclass[11pt]{article}
\pdfoutput=1
\usepackage[margin=1in]{geometry}
\usepackage[T1]{fontenc}
\usepackage{lmodern}
\usepackage{amsmath,amsfonts,amssymb,amsthm}
\usepackage{mathtools}
\usepackage[dvipsnames,svgnames,table]{xcolor}
\usepackage{microtype}
\usepackage{tikz}

\usepackage[pagebackref]{hyperref}
\hypersetup{
    pdftitle={Deterministic vs. randomized query complexity}, % title
    pdfauthor={Robin Kothari}, % author
    colorlinks=true, % false: boxed links; true: colored links
    linkcolor=blue, % color of internal links
    citecolor=blue, % color of links to bibliography
    urlcolor=blue % color of external links
}
\usepackage[capitalize,noabbrev,nameinlink]{cleveref}
\crefname{equation}{}{}
\Crefname{equation}{}{}

\renewcommand{\backref}[1]{}

\renewcommand{\backrefalt}[4]{%
\ifcase #1 %
\or
[p.\ #2]%
\else
[pp.\ #2]%
\fi}

\makeatletter
\renewcommand{\paragraph}{%
  \@startsection{paragraph}{4}%
  {\z@}{2ex \@plus 3.3ex \@minus .2ex}{-1em}%
  {\normalfont\normalsize\bfseries}%
}
\makeatother

\newtheorem{theorem}{Theorem}
\newtheorem{lemma}[theorem]{Lemma}

\theoremstyle{definition}

\theoremstyle{remark}
\newtheorem{remark}[theorem]{Remark}

\newcommand{\B}{\{0,1\}}

\DeclareMathOperator{\R}{R}
\DeclareMathOperator{\D}{D}
\DeclareMathOperator{\C}{C}
\DeclareMathOperator{\bs}{bs}
\DeclareMathOperator{\s}{s}

\newcommand{\tOmega}{\widetilde{\Omega}}

\begin{document}
%-----------------------------------------------------------------------------%
\title{\vspace{-2ex} Deterministic vs.~randomized query complexity}

\author{
Robin Kothari \\[0.5ex]
Google Quantum AI
}

\date{\vspace{-3ex}}
\maketitle

%-----------------------------------------------------------------------------%
\begin{abstract}
In 1989, Nisan proved that every total Boolean function $f$ satisfies $\D(f) = O(\R(f)^3)$, where $\D(f)$ and $\R(f)$ denote its deterministic and bounded-error randomized query complexities, respectively. We improve this upper bound to $\D(f) = O(\R(f)^{2.943})$. We obtain this from the degree bound $\deg(f) = O(\R(f)^{1.943})$, where $\deg(f)$ is the minimum degree of a real polynomial representing $f$. This follows from showing that every evasive Boolean function $f$ on $n$ variables (meaning $\D(f)=n$) satisfies $\R(f) = \Omega(n^{0.5148})$, which we prove using a shrinkage lemma for (smoothed) decision-tree depth, analogous to Subbotovskaya's formula-size shrinkage method.
\end{abstract}

%-----------------------------------------------------------------------------%
\section{Introduction}
\label{sec:intro}

We assume the reader is familiar with standard concepts in query complexity (also known as decision tree complexity); see~\cite{BdW02} for a gentle introduction to the topic. For a total Boolean function $f:\B^n\to\B$, its \emph{deterministic query complexity} $\D(f)$ is the minimum number of input bits a deterministic algorithm must query in the worst case to compute $f(x)$, and its \emph{(bounded-error) randomized query complexity} $\R(f)$ is the least $r$ for which a randomized algorithm makes at most $r$ queries on every run and outputs $f(x)$ with probability at least $2/3$ on every input $x\in\B^n$.

A basic question in query complexity asks how much smaller $\R(f)$ can be than $\D(f)$ for a total Boolean function. In 1989, Nisan~\cite{Nis91} proved that randomization can yield at most a cubic speedup, showing that every total Boolean function $f$ satisfies
\begin{equation}
    \D(f) \;=\; O\bigl(\R(f)^3\bigr).
\end{equation}
In the other direction, Ambainis et al.~\cite{ABB+17} gave a near-quadratic separation, which Ambainis, Iraids, and Kokainis~\cite[Theorem~2.2]{AIK26} later improved to 
\begin{equation}\label{eq:abb-sep}
    \D(f) \;=\; \Omega\bigl(\R(f)^2\bigr),
\end{equation}
which remains the largest known separation. We improve Nisan's cubic upper bound.

\begin{theorem}\label{thm:main}
For every total Boolean function $f:\B^n \to \B$,
\begin{equation}
    \D(f) \;=\; O\bigl(\R(f)^{2.943}\bigr).
\end{equation}
\end{theorem}

Note that this open problem specifically concerns \emph{bounded-error} randomized query complexity $\R(f)$. The analogous question for \emph{zero-error} randomized query complexity $\R_0(f)$ (the minimum worst-case expected number of queries of a randomized algorithm that never errs) is already resolved up to logarithmic factors.
The certificate complexity $\C(f)$ (the minimum number of bits of $x$ whose values force $f(x)$, maximized over inputs $x$) satisfies the classical bounds $\D(f) \le \C(f)^2$ and $\C(f) \le \R_0(f)$~\cite{BdW02}, yielding
\begin{equation}\label{eq:R0-bound}
    \D(f) \;\le\; \R_0(f)^2,
\end{equation}
and Ambainis et al.~\cite{ABB+17} constructed a nearly matching separation $\D(f) = \tOmega(\R_0(f)^2)$.

%-----------------------------------------------------------------------------%
\section{Breaking the Cubic Barrier}
\label{sec:barrier}
The standard proof of $\D(f)=O(\R(f)^3)$~\cite{Nis91,BBCMW01} goes through sensitivity $\s(f)$, block sensitivity $\bs(f)$, and certificate complexity $\C(f)$.
A block of bits is sensitive at $x$ if flipping all its bits changes $f(x)$. The largest number of sensitive bits (i.e., blocks of size 1) at any one input is $\s(f)$, and the largest number of pairwise disjoint sensitive blocks (of any size) at any one input is $\bs(f)$. The proof combines the inequalities
\begin{equation}
    \D(f) \;\le\; \bs(f)\C(f),
    \qquad
    \C(f) \;\le\; \s(f)\bs(f) \;\le\; \bs(f)^2,
    \qquad
    \bs(f) \;=\; O(\R(f)),
\end{equation}
which together yield $\D(f) = O(\R(f)^3)$. Once we commit to starting with $\D(f) \le \bs(f)\C(f)$, there is no way to get a subcubic upper bound by bounding $\bs(f)$ and $\C(f)$ separately in terms of $\R(f)$: the bound $\bs(f) = O(\R(f))$ is tight (for example, for the $\mathrm{OR}_n$ function), and $\C(f) = O(\R(f)^2)$ is tight~\cite{AIK26,BDK26}. We must therefore use a different upper bound on $\D(f)$ as a starting point.

A second proof of $\D(f)=O(\R(f)^3)$ has been possible since the resolution of the sensitivity conjecture by Huang~\cite{Huang19}, who proved that $\deg(f) \le \s(f)^2$. This proof goes through exact real-polynomial degree $\deg(f)$ instead of $\C(f)$. Using an upper bound on $\D(f)$ due to Midrij\=anis~\cite{Mid04}, we get
\begin{equation}
    \D(f) \;\le\; \bs(f)\deg(f),
    \qquad
    \deg(f) \;\le\; \s(f)^2 \;\le\; \bs(f)^2,
    \qquad
    \bs(f) \;=\; O(\R(f)),
\end{equation}
which again yields $\D(f) = O(\R(f)^3)$.

To improve $\D(f) = O(\R(f)^3)$ along this route, we must beat the quadratic bound $\deg(f) = O(\R(f)^2)$, because $\bs(f) = O(\R(f))$ is already tight. Unlike $\C(f) = O(\R(f)^2)$, however, $\deg(f) = O(\R(f)^2)$ was \emph{not} known to be tight: the largest known separation between $\deg(f)$ and $\R(f)$ is only $\deg(f) = \Omega(\R(f)^{1.3267\dots})$, attained by the balanced binary $\mathrm{NAND}$ tree~\cite{SW86,San95}.

We prove the following subquadratic upper bound on exact polynomial degree in terms of randomized query complexity.

\begin{theorem}\label{thm:deg}
For every total Boolean function $f:\B^n \to \B$,
\begin{equation}
    \deg(f) \;=\; O\bigl(\R(f)^{1.943}\bigr).
\end{equation}
\end{theorem}

\begin{proof}[Proof of \cref{thm:main} using \cref{thm:deg}]
Combining Midrij\=anis's bound $\D(f) \le \bs(f)\deg(f)$~\cite{Mid04} with Nisan's bound $\bs(f) = O(\R(f))$~\cite{Nis91} and \cref{thm:deg} yields $\D(f) = O\bigl(\R(f)^{2.943}\bigr)$.
\end{proof}

To prove \cref{thm:deg}, we may assume without loss of generality that $f$ has full degree ($\deg(f) = n$): if $\deg(f) < n$, fixing the variables outside a maximum-degree monomial to $0$ keeps the degree unchanged without increasing $\R(f)$.  Since $\deg(f) \leq \D(f)$, any full-degree function on $n$ variables is \emph{evasive}, which means it satisfies $\D(f) = n$. This raises the broader question of lower-bounding $\R(f)$ for evasive functions.
(The evasiveness of Boolean functions has been studied since the 1970s and several conjectures remain open~\cite{WikiEvasiveness}.)

What is the minimum possible randomized query complexity $\R(f)$ of an evasive function on $n$ variables? The best known upper bound is again given by the balanced binary $\mathrm{NAND}$ tree, which has $\deg(f) = \D(f) = n$ and $\R(f) = \Theta(n^{\beta})$ with $\beta = \log_2\bigl((1 + \sqrt{33})/4\bigr) \approx 0.7537$~\cite{SW86,San95}. On the lower-bound side, Nisan's bound yields only $\R(f) = \Omega(n^{1/3})$ for general evasive total Boolean functions, while zero-error randomized algorithms satisfy $\R_0(f) \ge \sqrt{n}$ by \cref{eq:R0-bound}, and Huang's theorem~\cite{Huang19} gives $\R(f) = \Omega(\sqrt{n})$ when $\deg(f) = n$. 

%Recall that a function on $n$ variables is \emph{evasive} if $\D(f) = n$. 
We prove that $\R(f) = \Omega(n^{0.5148})$ for every evasive Boolean function, without needing the stronger assumption of $\deg(f)=n$.

\begin{theorem}\label{thm:evasive}
Every evasive Boolean function $f:\B^n \to \B$ satisfies
\begin{equation}
    \R(f) \;=\; \Omega\bigl(n^{0.5148}\bigr).
\end{equation}
\end{theorem}

\begin{proof}[Proof of \cref{thm:deg} using \cref{thm:evasive}]
Let $d := \deg(f)$. Pick a monomial of degree $d$ in the multilinear polynomial representing $f$, and fix all other $n - d$ variables to $0$ to obtain $g : \B^d \to \B$. That monomial survives with the same nonzero coefficient, so $d = \deg(g) \le \D(g) \le d$, meaning $g$ is evasive on $d$ variables. By \cref{thm:evasive}, $\R(f) \ge \R(g) = \Omega(d^{0.5148})$, and hence $\deg(f) = d = O\bigl(\R(f)^{1/0.5148}\bigr) = O\bigl(\R(f)^{1.943}\bigr)$ (since $1/0.5148 = 1.9425\ldots < 1.943$).
\end{proof}

To summarize, we have shown that \cref{thm:evasive} implies \cref{thm:deg}, which implies \cref{thm:main}, and hence it suffices to prove \cref{thm:evasive}. So far only standard tools have been used: Given only the statement of \cref{thm:evasive}, an expert could deduce \cref{thm:main}.

%-----------------------------------------------------------------------------%
\section{Randomized Query Complexity of Evasive Functions}
\label{sec:proof}

To prove a lower bound on randomized query complexity, one must choose a lower-bound technique. The most novel aspect of this work is the choice of proof technique: we use an analog of Subbotovskaya's shrinkage method~\cite{Sub61}.

\paragraph{Subbotovskaya's formula-size lower bound.}
In this lower bound, the main result is that randomly choosing one input bit and fixing it to a random value shrinks the expected De Morgan formula size of an $n$-variable function by a factor of $1 - \frac{3}{2n}$. Just shrinking it by $1 - \frac{1}{n}$ follows from linearity of expectation; the extra factor $3/2$ is the nontrivial part. Once we know this, we can take the parity function and apply this result $n - 1$ times (with $k = n, n - 1, \dots, 2$ remaining variables): we are left with a nontrivial $1$-bit function (which must have formula size at least $1$), while the formula size has shrunk by a factor of $\prod_{k=2}^{n}\bigl(1 - \frac{3}{2k}\bigr) \le \exp\bigl(-\frac{3}{2}\sum_{k=2}^{n}\frac{1}{k}\bigr) \le \bigl(\frac{2}{n+1}\bigr)^{3/2} = O(n^{-3/2})$, and therefore the formula size of parity must be $\Omega(n^{3/2})$.

In this proof, random restrictions work because parity is not significantly simplified by fixing a random bit to a random value. In adapting this proof technique to our setting, we face two immediate problems.

\paragraph{Evasiveness and restrictions.}
The first problem is that a random restriction need not preserve evasiveness: for example, for the $\mathrm{OR}_n$ function, setting a single bit to $1$ immediately trivializes the function, so we cannot choose the bit values at random. However, the definition of evasiveness gives a restriction-based characterization as well: for an evasive function $f$ on $n$ variables, no matter which variable $x_i$ is queried, there exists an answer $b_i \in \B$ such that the resulting $(n - 1)$-bit function $f|_{x_i = b_i}$ is still evasive (if this were not the case, the original function would have deterministic query complexity strictly less than $n$). At each stage, we first fix an evasiveness-preserving answer $b_i$ for each remaining coordinate of the current function. We then average over $i$, using the same restriction $x_i=b_i$ for every deterministic tree in the randomized algorithm.

We now want a \emph{shrinkage lemma} for randomized query complexity that says, roughly, that for an evasive function $f$ on $n$ variables, there is always a coordinate $i$ whose restriction $x_i = b_i$ drops $\R(f)$ by a factor of $1 - \gamma/n$ for some constant $\gamma > 1/2$, i.e., $\R(f|_{x_i = b_i}) \le (1 - \gamma/n)\R(f)$. We would then repeat this $n - 1$ times and end up with a nontrivial $1$-bit function. The complexity would shrink by a factor of $\prod_{k = 2}^{n}(1 - \gamma/k) \le \bigl(\frac{2}{n+1}\bigr)^{\gamma} = O(n^{-\gamma})$, immediately giving $\R(f) = \Omega(n^{\gamma})$.

\paragraph{$\R(f)$ is not smooth.}
The second problem is that $\R(f)$ itself is too discontinuous to prove this kind of shrinkage lemma directly. Even for a single deterministic decision tree $T$ of depth $d$, there can be many leaves at depth $d$: restricting a variable may eliminate some of them without changing the depth, even though we have made progress. The depth can stay stuck at $d$ until the very last depth-$d$ leaf is removed, at which point it suddenly drops by $1$. In short, worst-case depth is not a smooth, continuous measure of progress. So let us define a smooth analog of worst-case depth. (A similar idea appears in the formula-shrinkage literature as well~\cite{IN93,PZ93}.)

For a deterministic decision tree $T$ (assuming no variable is queried twice along a path), writing $\mathrm{leaves}(T)$ for its set of leaves and $|\ell|$ for the depth of leaf $\ell$, the usual depth is
\begin{equation}
    \mathrm{depth}(T) \;=\; \max_{\ell \in \mathrm{leaves}(T)} |\ell|.
\end{equation}
We smooth this maximum by exponentiating each leaf depth $|\ell|$ with a base $B > 1$, summing over all leaves, and taking a logarithm:
\begin{equation}
    W_B(T) \;:=\; \sum_{\ell \in \mathrm{leaves}(T)} B^{|\ell|},
    \qquad
    \Phi_B(T) \;:=\; \log_{2B} W_B(T).
\end{equation}
For any fixed $B > 1$, the quantity $\Phi_B(T)$ is a smooth proxy for $\mathrm{depth}(T)$ within a constant factor:
\begin{equation}\label{eq:potential-depth}
    \frac{\ln B}{\ln(2B)}\,\mathrm{depth}(T) \;\le\; \Phi_B(T) \;\le\; \mathrm{depth}(T),
\end{equation}
with $\Phi_B(T) = 0$ for a leaf and $\Phi_B(T) = 1$ for a $1$-query tree. Both bounds in \cref{eq:potential-depth} are immediate for a tree of depth $d$: a single deepest leaf gives $W_B(T) \ge B^d$ (the lower bound), while having at most $2^d$ leaves each contributing at most $B^d$ gives $W_B(T) \le 2^d B^d = (2B)^d$ (the upper bound, attained by the complete binary tree of depth $d$). Our measure is also related to the one used by Rossman to study decision-tree shrinkage under random restrictions~\cite[Lemma~20]{Ros17}.

With these two fixes in place, we can state the shrinkage lemma for deterministic decision trees. For a randomized decision tree $\mathcal{T}$, which is a probability distribution over deterministic decision trees, we use the expected potential $\Phi(\mathcal{T}) := \mathbb{E}_{T \sim \mathcal{T}}[\Phi_B(T)]$. Averaging the inequality below over $T \sim \mathcal{T}$ gives the same shrinkage bound for $\mathcal{T}$.

\begin{lemma}[Shrinkage lemma]\label[lemma]{lem:tree-drop}
Let $B := 1.52$ and $\gamma := 0.5148$. For every deterministic decision tree $T$ on $n$ variables $x_1, \dots, x_n$ \textup{(}in which no variable is queried twice along a root-to-leaf path\textup{)} and every $b_1, b_2, \dots, b_n \in \B$, we have
\begin{equation}\label{eq:drop-goal}
    \frac{1}{n}\sum_{i=1}^{n} \Phi_B(T|_{x_i = b_i}) \;\le\; \left(1 - \frac{\gamma}{n}\right)\Phi_B(T),
\end{equation}
where $T|_{x_i = b_i}$ is the tree that skips each $x_i$-query in $T$ by taking the $b_i$-branch.
\end{lemma}

We defer the proof of \cref{lem:tree-drop} to \cref{sec:drop} and first deduce \cref{thm:evasive}.

\begin{proof}[Proof of \cref{thm:evasive} using \cref{lem:tree-drop}]
Let $\mathcal{T}$ be an optimal randomized decision tree for $f$ of depth $r := \R(f)$ (removing any repeated queries along a root-to-leaf path), and take $B = 1.52$ and $\gamma = 0.5148$ as in \cref{lem:tree-drop}. Since $\Phi_B(T) \le \mathrm{depth}(T) \le r$ for every sampled tree, $\Phi(\mathcal{T}) \le r$.

For each of the $k$ remaining coordinates $i$, fix an answer $b_i \in \B$ that keeps the restricted function evasive. Averaging \cref{lem:tree-drop} over $T\sim\mathcal{T}$ gives a coordinate $i$, which does not depend on the input $x$, such that $\Phi(\mathcal{T}|_{x_i = b_i}) \le (1 - \gamma/k)\,\Phi(\mathcal{T})$. The tree $\mathcal{T}|_{x_i = b_i}$ still computes the restricted function with error at most $1/3$. Repeating this for $k = n, n - 1, \dots, 2$ leaves a nonconstant $1$-bit function $f_1$ with a randomized tree $\mathcal{T}_1$ satisfying
\begin{equation}\label{eq:pot-shrink}
    \Phi(\mathcal{T}_1)
    \;\le\; r \prod_{k = 2}^{n}\left(1 - \frac{\gamma}{k}\right)
    \;\le\; r \exp\!\left(-\gamma\sum_{k = 2}^{n}\frac{1}{k}\right)
    \;\le\; r\left(\frac{2}{n + 1}\right)^{\gamma},
\end{equation}
where we used $1 - x \le e^{-x}$ and $\sum_{k=2}^{n} \frac{1}{k} \ge \int_{2}^{n+1} \frac{\mathrm{d}x}{x} = \ln\frac{n+1}{2}$.
On the other hand, since $\mathcal{T}_1$ computes a nonconstant $1$-bit function (the identity or its negation) with error at most $1/3$, it must query the remaining bit with probability at least $1/3$ (as any $0$-query tree errs on one of the two inputs), so $\Phi(\mathcal{T}_1) \ge \frac{1}{3}$. Comparing with \cref{eq:pot-shrink} gives $\R(f) = r \ge \frac{1}{3}\bigl(\frac{n + 1}{2}\bigr)^{\gamma} = \Omega(n^{0.5148})$.
\end{proof}

\begin{remark}[Evasive partial functions and general error]
The same proof applies verbatim to any evasive partial function $f : \mathcal{D} \to \Sigma$ ($\mathcal{D} \subseteq \B^n$) with an arbitrary output alphabet $\Sigma$, yielding $\R(f) = \Omega(n^{0.5148})$. At $k = 1$, $\D(f_1) = 1$ forces both $0$ and $1$ to lie in the restricted domain with $f_1(0) \neq f_1(1)$, so any $0$-query tree still errs on at least one of the two inputs. Likewise, for arbitrary error $\varepsilon \in (0, 1/2)$, replacing $1/3$ by $\varepsilon$ gives $\R_{\varepsilon}(f) \ge (1 - 2\varepsilon)\bigl(\frac{n + 1}{2}\bigr)^{0.5148}$.
\end{remark}

%-----------------------------------------------------------------------------%
\section{Shrinkage Lemma}
\label{sec:drop}

\begin{proof}[Proof of \cref{lem:tree-drop}]
We prove more generally that for any $B > 1$ and $\gamma > 0$ satisfying \cref{eq:feas} below,
\begin{equation}\label{eq:gen-drop}
    \frac{1}{n}\sum_{i=1}^{n} \Phi_B(T|_{x_i = b_i}) \;\le\; \left(1 - \frac{\gamma}{n}\right)\Phi_B(T),
\end{equation}
and then verify $B = 1.52$ and $\gamma = 0.5148$ in Step~4.

\paragraph{Step 1: Switch to an easier potential.}
Rearranging \cref{eq:gen-drop}, we want the average drop in potential under a single restriction to satisfy
\begin{equation}\label{eq:drop-rearr}
    \frac{1}{n}\sum_{i=1}^{n}\bigl(\Phi_B(T) - \Phi_B(T|_{x_i = b_i})\bigr)
    \ge \frac{\gamma}{n}\,\Phi_B(T),
    \qquad \text{or equivalently,} \qquad
    \sum_{i=1}^{n}\ln\frac{W}{W_i} \ge \gamma\ln W,
\end{equation}
where $W := W_B(T)$ and $W_i := W_B(T|_{x_i = b_i})$, and recall that $\Phi_B(S) = \log_{2B} W_B(S)$ for any tree $S$.

Both $W$ and $W_i$ are sums over leaves, so their ratio is awkward to analyze one leaf at a time. The difference $W-W_i$ is easier because we can sum the weight lost by each leaf. Since $W_i/W \in (0,1]$, we can apply $\ln(1+x) \le x$ with $x=W_i/W-1>-1$. This gives $\ln(W/W_i) \ge (W-W_i)/W$, so it suffices to prove
\begin{equation}\label{eq:unlogged-goal}
    \sum_{i=1}^{n}\frac{W - W_i}{W} \;\ge\; \gamma\ln W.
\end{equation}

\paragraph{Step 2: Reduce to an inequality on a single tree.}
The left-hand side of \cref{eq:unlogged-goal} is still hard to work with since it involves $n$ restricted trees. Each inherits its leaves from $T$, so we can reverse the order of summation (from first summing over $i$ and then $\ell$) and track one original leaf $\ell$ across all restrictions. Restricting one coordinate on the path to a leaf $\ell$ either deletes the leaf (dropping its contribution to the weight from $B^{|\ell|}$ to $0$) or shortens its path by exactly one query, since the coordinate occurs only once there. In the latter case the leaf loses a fraction $c := 1 - 1/B$ of its weight since it drops from $B^{|\ell|}$ to $B^{|\ell|-1}$. Thus
\begin{equation}\label{eq:per-leaf-loss}
    W - W_i \;=\; \sum_{\ell \in \mathrm{leaves}(T)} \mathrm{loss}(i, \ell),
    \qquad
    \mathrm{loss}(i, \ell) \;:=\;
    \begin{cases}
        0 & \text{if $x_i$ is not queried on $\ell$'s path,} \\
        c\,B^{|\ell|} & \text{if $\ell$ follows $x_i = b_i$ (\emph{hit}),} \\
        B^{|\ell|} & \text{if $\ell$ follows $x_i = 1 - b_i$ (\emph{miss}).}
    \end{cases}
\end{equation}

Summing over $i = 1, \dots, n$ and swapping the order of summation gives
\begin{equation}\label{eq:sum-swap}
    \sum_{i=1}^{n}(W - W_i)
    \;=\; \sum_{i=1}^{n}\sum_{\ell \in \mathrm{leaves}(T)} \mathrm{loss}(i, \ell)
    \;=\; \sum_{\ell \in \mathrm{leaves}(T)}\sum_{i=1}^{n} \mathrm{loss}(i, \ell)
    \;=\; \sum_{\ell \in \mathrm{leaves}(T)} B^{|\ell|}\bigl(c\,h_\ell + m_\ell\bigr),
\end{equation}
where $h_\ell$ and $m_\ell$ count the hits and misses along the path to $\ell$, so $h_\ell + m_\ell = |\ell|$. Since the path queries distinct variables, the inner sum has $h_\ell$ terms equal to $c\,B^{|\ell|}$, $m_\ell$ terms equal to $B^{|\ell|}$, and all remaining terms equal to $0$.
Dividing \cref{eq:sum-swap} by $W$, we can rewrite our goal from \cref{eq:unlogged-goal} as
\begin{equation}\label{eq:hit-miss-exp}
    \gamma\ln W
    \;\le\; \sum_{i=1}^{n}\frac{W - W_i}{W}
    \;=\; \sum_{\ell \in \mathrm{leaves}(T)} \frac{B^{|\ell|}}{W}\bigl(c\,h_\ell + m_\ell\bigr)
    \;=\; \sum_{\ell \in \mathrm{leaves}(T)} \pi_\ell\bigl(c\,h_\ell + m_\ell\bigr),
\end{equation}
where $\pi_\ell := B^{|\ell|}/W$ defines a probability distribution on the leaves of $T$. Thus we now only need to prove an inequality about one arbitrary tree $T$.

\paragraph{Step 3: Use a random walk to lower-bound the average path cost.}
Write $C_\ell := c\,h_\ell + m_\ell$ for the cost of the path to leaf $\ell$ and $\overline C := \mathbb{E}_{\ell \sim \pi}[C_\ell]$ for its average. In this notation, \cref{eq:hit-miss-exp} asks us to prove $\gamma\ln W \le \overline C$, or equivalently $W e^{-\overline C/\gamma} \le 1$. See \cref{fig:leaf-costs} for a three-leaf example.

\begin{figure}[ht]
    \begin{minipage}{0.20\linewidth}
        \centering
        \begin{tikzpicture}[x=9mm,y=8mm,font=\small,inner sep=1pt,
            query/.style={circle,draw}, leaf/.style={rectangle,fill,inner sep=1.6pt}]
            \node[query] (root) at (0,0) {$x_1$};
            \node[query] (child) at (1,-1) {$x_2$};
            \draw (root) -- node[above left] {$m$} (-1,-1) node[leaf] {};
            \draw (root) -- node[above right] {$h$} (child);
            \draw (child) -- node[above left] {$m$} (0,-2) node[leaf] {};
            \draw (child) -- node[above right] {$h$} (2,-2) node[leaf] {};
        \end{tikzpicture}
    \end{minipage}\qquad
    \begin{minipage}{0.7\linewidth}\vspace{-2ex}
        \caption[Leaf weights and average path cost]{From left to right, the paths $m$, $hm$, and $hh$ ($m$ for a miss, $h$ for a hit)
        have weights $B,B^2,B^2$ and costs $1,c+1,2c$, respectively.\newline
        $W = B+2B^2$.\newline
        $\overline C = \sum_\ell\pi_\ell(c\,h_\ell+m_\ell) = [B+(c+1)B^2+2cB^2]/W$.}
        \label{fig:leaf-costs}
    \end{minipage}
\end{figure}
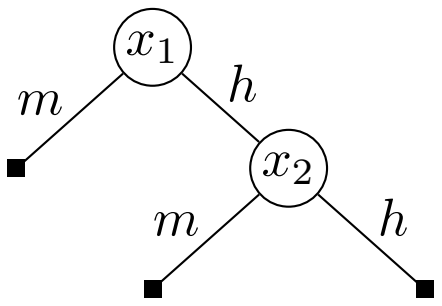

The difficulty with $W e^{-\overline C/\gamma}$ is that the expectation is in the exponent.
It would be easier to upper bound $W\,\mathbb{E}_{\ell\sim\pi}[e^{-C_\ell/\gamma}]$, since we can bring $W$ inside the sum and use $W\pi_\ell = B^{|\ell|}$ for each leaf.
Since $x\mapsto e^{-x/\gamma}$ is convex, Jensen's inequality bounds the first expression by the second, giving
\begin{equation}\label{eq:discounted-weight}
    W e^{-\overline C/\gamma}
    \;\le\; \sum_\ell B^{|\ell|} e^{-C_\ell/\gamma}
    \;=\; \sum_\ell (B e^{-c/\gamma})^{h_\ell}\,(B e^{-1/\gamma})^{m_\ell}.
\end{equation}
If we set $\alpha := B e^{-c/\gamma}$ and $\beta := B e^{-1/\gamma}$, this expression becomes $\sum_\ell \alpha^{h_\ell} \beta^{m_\ell}$. This is exactly the total probability of reaching any leaf if we start a random walk at the root and pick the hit branch with probability $\alpha$, the miss branch with probability $\beta$, and stop otherwise. Thus the leaf probabilities sum to at most $1$, and our proof is complete, whenever the branch probabilities satisfy
\begin{equation}\label{eq:feas}
    \alpha + \beta \;=\; B\bigl(e^{-c/\gamma} + e^{-1/\gamma}\bigr) \;\le\; 1.
\end{equation}

\paragraph{Step 4: Verify the parameters.}
Setting $B = 1.52$ (so $c = 1 - 1/1.52$) and $\gamma = 0.5148$, a direct calculation gives
\begin{equation}\label{eq:param-check}
    \alpha = B e^{-c/\gamma} = 0.782055\ldots,
    \quad
    \beta = B e^{-1/\gamma} = 0.217884\ldots,
    \quad
    \alpha + \beta = 0.999939\ldots < 1,
\end{equation}
so \cref{eq:feas} holds, completing the proof.
\end{proof}

\begin{remark}[Optimal parameters]
Maximizing $\gamma$ subject to \cref{eq:feas} over $B > 1$ gives $B \approx 1.51930$ and $\gamma \approx 0.514833$, which sharpens the headline bounds slightly to $\R(f) = \Omega(n^{0.51483})$, $\deg(f) = O(\R(f)^{1.94238})$, and $\D(f) = O(\R(f)^{2.94238})$.
\end{remark}

\begin{remark}[Stronger lower-bound measures]\label{rem:measures}
With minor modifications, this argument also yields \crefrange{thm:main}{thm:evasive} with $\R(f)$ replaced by the logarithm of Jain--Klauck's query-complexity partition bound~\cite{JK10}, approximate conical junta degree~\cite{GJ16}, or randomized sabotage complexity $\operatorname{RS}(f)$~\cite{BDK18}. We do not pursue these extensions here.
\end{remark}

%-----------------------------------------------------------------------------%
\section*{AI Methodology}

The main result of this work was obtained by Gemini 4 Neon and Gemini 4 Carbon using the Cogentic harness~\cite{CGJ+26}. The models had access to my personal notes on query complexity, which I assembled over the past year using ChatGPT, Claude, and Gemini. These notes contain what I believe are the important definitions, complexity measures, relationships, and separations in query complexity, along with a list of interesting Boolean functions and their complexity measures.

After Gemini obtained the result, I digested and simplified the proof. I then guided Gemini to write the exposition above one paragraph at a time in the way I think the result should be presented. Claude Fable 5.2 and GPT 6.2 Astra also provided helpful feedback on the manuscript to improve the exposition.

%-----------------------------------------------------------------------------%
\section*{Acknowledgements}

I thank Ronald de Wolf for many discussions on query complexity and comments on this manuscript.

%-----------------------------------------------------------------------------%
\bibliographystyle{alphaurl}
\bibliography{refs}

\end{document}